# Representation Matters: Multi-View Code Representations for More Effective AI-Assisted Refactoring Detection

Marouane Achraf [1], Tarik Houichime [2], Younes El Amrani [1]

[1] *LRIT Laboratory, Faculty of Sciences in Rabat, Mohammed V University, Rabat, Morocco*
*(*marouane_achraf@um5.ac.ma*), (*y.elamrani@um5.ac.ma*)*
[2] *Meridian Team, LyRICA Laboratory, School of Information Sciences, Rabat 10100, Morocco*
*(thouichime@esi.ac.ma)*

***Abstract* – Prior studies represent source code either as token sequences, which capture lexical cues, or as syntactic structures, which make hierarchy explicit, and multi-view approaches tie the representation to the model design. This paper asks whether enriching the code representation alone, with the model unchanged, improves refactoring detection. The hypothesis is that combining sequential and structural views yields more precise and stable detection than either single view. In a controlled experiment, a Transformer encoder and a graph neural network are trained independently, their embeddings are frozen, and a lightweight classifier uses their concatenation. The dataset contains 6,000 Python function pairs drawn from 24 open-source repositories, with labels validated by experts on a sample, and evaluation uses ten-fold cross-validation grouped by commit. The multi-view representation significantly outperforms both single-view baselines across all folds, mainly by reducing false positives. These findings suggest that representation enrichment offers a practical, model-agnostic direction for code intelligence tools, to be extended to other programming languages and tasks.**

**Corresponding author:** Marouane Achraf,
*LRIT Laboratory, Faculty of Sciences in Rabat, Mohammed V University, Rabat, Morocco*
**Email:** marouane_achraf@um5.ac.ma

## 1. Introduction

The effectiveness of artificial intelligence (AI) depends fundamentally on how the objects it operates on are represented. Humans perceive the world through multiple senses simultaneously, interacting with objects through sight, touch, and sound, a natural form of multi-view understanding. In machine learning, representation determines what information is available to the model, and information that is absent from the representation cannot be recovered by downstream processing, regardless of model capacity. Just as a model trained on black-and-white images can never learn to detect colors, regardless of its sophistication, a code model cannot recover signals that its representation never encoded. Yet the dominant strategy in modern AI is to rely on general-purpose models whose representations are optimized for versatility rather than for any specific artifact type [1]. This generality is a strength for broad applicability, but it raises a question: When applied to a specific domain and task, does the general-purpose representation preserve all the information that matters? If not, can the representation be enriched to carry more task-relevant signal, and does this enrichment translate into measurably better AI performance?

This tension is particularly acute in software engineering, where AI models are increasingly used for code generation, review, and automated refactoring [2], [3], [4]. Source code conveys meaning simultaneously through two channels: Its surface token sequence (lexical/semantic) and its syntactic structure (hierarchy, nesting, control flow). A representation that captures only one channel, however expressive, creates systematic blind spots. Sequential token representations [2], [3], [4] excel at capturing identifiers, application programming interface (API) usage, and local edit context, but they do not explicitly encode structural relationships. Structural representations [5], [6], [7], [8] make hierarchy and syntactic roles explicit, but may under-emphasize lexical signals that carry intent. When AI tools produce code changes that resemble refactoring [9], detecting such quality-improving transformations reliably requires evidence from both channels.

This observation motivates what is termed here a representation-first approach: Rather than modifying model architectures or training procedures, this approach asks whether AI effectiveness on code tasks can be improved simply by providing the model with a richer representation of the code artifact, one that integrates complementary information channels [10], [11]. In current practice, code representations fall into two families. Sequential approaches treat code as token streams, capturing lexical cues but without explicit structural encoding [1], [2], [3], [4]. Structural approaches use parsed forms such as abstract syntax trees [5], [6], [7], [8], making hierarchy and syntactic roles explicit but potentially under-emphasizing lexical signals. From a representation-first perspective, these two families are not competing alternatives but complementary information channels, each preserving what the other discards [12]. This paper investigates multi-view representation, integrating sequential and structural views, as a concrete instantiation of this approach, using refactoring detection as the evaluation task because it naturally requires both lexical and structural evidence and demands high precision to avoid eroding developer trust. A broad, quality-driven definition of refactoring is adopted: A code transformation is considered a refactoring if it improves measurable code quality (complexity, size, maintainability) without changing external behavior. This differs from catalog-based definitions [9] that enumerate specific transformation types, and is further discussed in Section 6 (Construct validity).

To test whether richer representation improves AI performance, a deliberately simple diagnostic framework is designed. Two views, a sequential Transformer encoder [13] and a structural graph neural network (GNN) [8], are trained independently, their embeddings are frozen, and a lightweight classifier operates on the concatenated multi-view representation. This frozen concatenation design ensures that any performance difference is attributable to the information content of the representation, not to architectural complexity or joint training effects. If the multi-view representation provides the classifier with more task-relevant information than either view alone, it is expected to yield more reliable detection; and if combining complementary evidence reduces dependence on any single information channel, more stable outcomes are expected across evaluation conditions. Specifically, this work makes four contributions:

(1) A representation-first thesis is articulated and empirically tested: That AI effectiveness on code tasks can be improved by enriching the input representation rather than modifying the model, using refactoring detection [9] as a case study.

(2) A controlled diagnostic framework (frozen embeddings, raw concatenation, and a lightweight classifier) is designed to isolate representation content as the key variable.

(3) A dataset of 6,000 Python function pairs from 24 repositories is constructed and validated, labeled via a strict multi-dimensional quality rule with ~90% expert agreement [14], [15], [16].

(4) Empirical evidence is provided that multi-view representation significantly outperforms both monoview baselines (F1: 0.862 vs. 0.772/0.690; $p < 0.001$, Cohen's $d > 2.9$), with an 85% false-positive reduction versus the sequential baseline and the lowest F1 variance across folds.

These contributions are guided by three research questions:

**RQ1**: *Does enriching the code representation with complementary views improve AI effectiveness on refactoring detection compared to single-view representations?*

**RQ2**: *Does multi-view representation reduce sensitivity to data variation, yielding more consistent detection across evaluation conditions?*

**RQ3**: *What is the relative contribution of each view, and under what conditions does one view compensate for the other's blind spots?*

### *1.1. Synopsis*

Section 2 reviews related work on code representation, multi-view learning, and refactoring detection. Section 3 details the methodology, including the three-pipeline diagnostic framework, dataset construction, and evaluation protocol. Section 4 reports the experimental setup. Section 5 presents results and discussion, addressing each research question. Section 6 discusses threats to validity. Section 7 concludes.

## 2. Related Work

The representation-first thesis advanced in this paper draws on three converging research areas: How source code is represented for machine learning, how multiple representations can be combined, and how refactoring is detected in practice. Each area is reviewed below, identifying the gap that motivates the present work.

### *2.1. Code Representation*

Source code representation for machine learning has been organized into two broad families: sequential and structural [1]. The distinction is fundamental because each family captures different aspects of the same artifact and provides different information to downstream models. Sequential representations treat code as a stream of tokens, enabling the use of architectures originally designed for natural language [13]. The current generation relies on Transformer-based pre-training on large code corpora: CodeBERT [2] learns contextual embeddings from bimodal code-natural language data, CodeT5 [3] extends this with an identifier-aware encoder-decoder design, and CodeReviewer [4] pre-trains specifically on code diffs and review comments. These models encode code as a flat token sequence without explicit structural information. Structural representations encode code through its parsed form, typically the abstract syntax tree (AST). Explicit structural information has been shown to improve code classification [5]. Path-based representations were subsequently introduced [6], gated graph neural networks were applied to program graphs [7], and graph convolutional networks (GCNs) were proposed for graph-structured data [8]. From a representation-first perspective, these two families are complementary information channels. It has been shown that pre-trained code models capture syntactic structure only partially [12], suggesting that explicit structural views carry information that sequential pre-training does not fully internalize.

### *2.2. Multi-View Code Representation*

Multi-view learning leverages multiple representations of the same instance, based on the principle that complementary views carry information no single view captures alone [10], [11]. In code intelligence, GraphCodeBERT [17] augments token sequences with data-flow edges during pre-training. AST structure has been combined with sequential input for code summarization [18], and lexical and syntactic features have been fused for clone detection [19]. UniXcoder [20] unifies multiple code representations within a single pre-trained model. However, these approaches integrate views within the model architecture or training procedure, making it difficult to determine how much of the improvement comes from the richer representation versus the architectural design or training strategy. This leaves a fundamental question unanswered: To what extent does the information content of the representation, independent of model architecture and training, determine downstream effectiveness?

### *2.3. Refactoring Detection*

Refactoring, restructuring code without changing its external behavior [9], has been studied from empirical [21], [22] and tool-building perspectives. RefactoringMiner [23], [24] and RefDiff [25] match before/after code elements using AST differencing and signature matching, achieving high precision on catalog-defined refactoring types but not generalizing to non-catalog transformations. Machine learning approaches remain scarce: The relationship between developer experience and refactoring has been studied [26], detection has been augmented with explanations from commit messages [27], and refactorings have been recommended from feature requests [28]. None investigate how representation choice affects detection effectiveness.

### *2.4. Conclusion of Related Work*

Across these three areas, a consistent pattern emerges: Code representations are developed and evaluated within single families, multi-view integration remains entangled with model training, and refactoring detection has not been studied as a representation problem. The existing literature demonstrates that sequential and structural representations capture complementary aspects of code [1], [12], and that multi-view learning can improve downstream performance [10], [11], [17], [19]. Yet no prior work has isolated whether the performance gain comes from the richer representation itself or from the architectural and training choices that accompany it. This gap is precisely what the representation-first thesis addresses. By freezing both view encoders and combining their embeddings without joint optimization, the present work provides the first controlled test of whether enriching the code representation, independent of model design, improves refactoring detection.

## 3. Methodology

Having established that sequential and structural representations capture complementary code information and that no prior work has isolated the representational contribution to refactoring detection, the next step is to describe the diagnostic framework designed to test this thesis. This section presents the three-pipeline architecture (Section 3.1), the individual view implementations (Sections 3.2–3.4), the dataset construction process (Section 3.5), and the evaluation protocol (Sections 3.6–3.7).

### *3.1. Framework Design: A Diagnostic Instrument*

The framework is designed as a diagnostic instrument rather than a production system. Its central purpose is to determine whether a multi-view code representation carries more task-relevant information than either single view alone. To isolate the effect of representation content, all other experimental factors, training data, evaluation protocol, and class weighting, are held constant across the three evaluation pipelines shown in Figure 1. Pipelines 1 and 2 (dashed box) serve as monoview baselines, each with a jointly trained linear head, whereas Pipeline 3 (bold box) operates on frozen embeddings through a lightweight MLP. Because all pipelines share the same dataset, splits, class weighting, and evaluation protocol, the input representation is the only experimental variable.

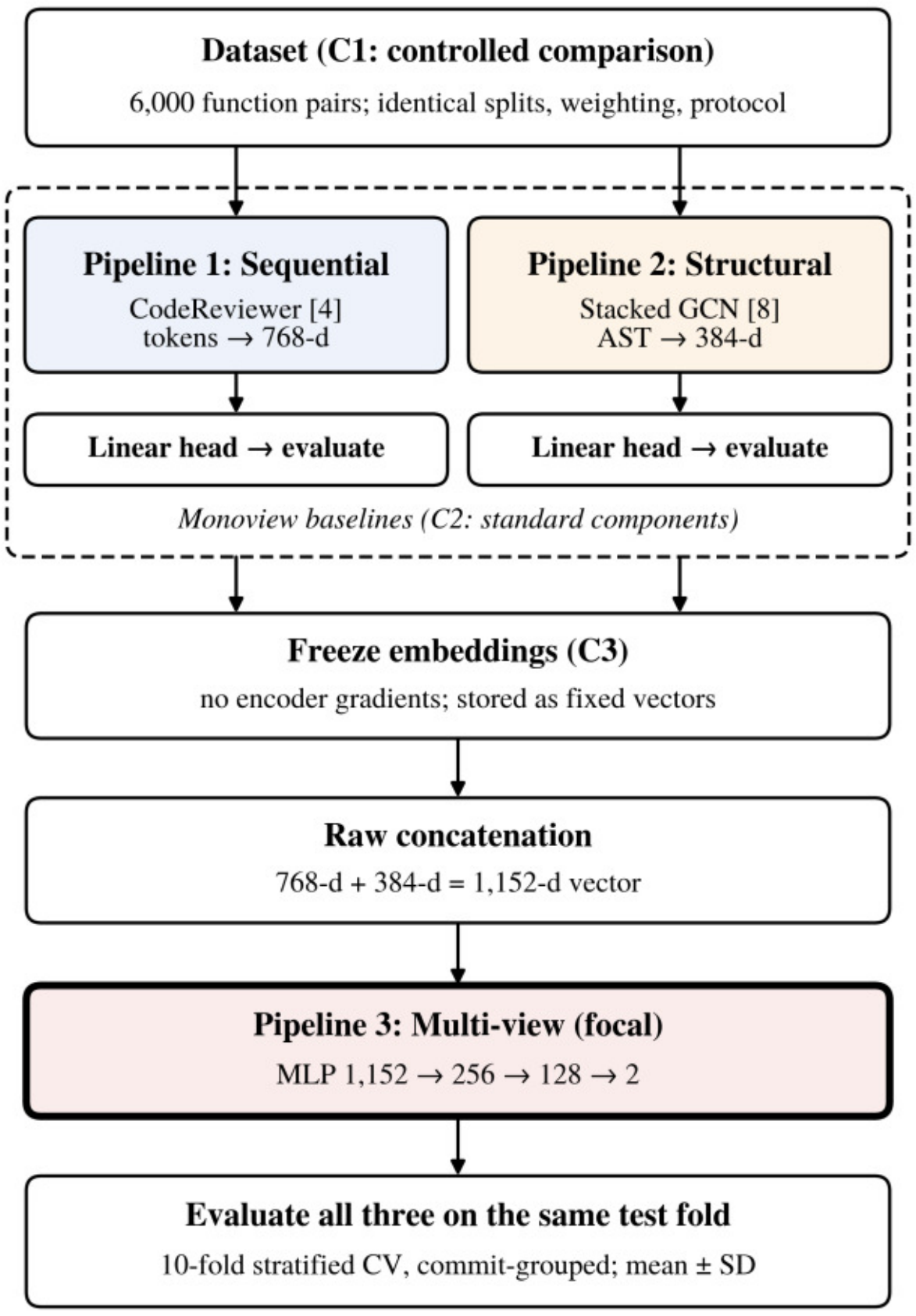

*Figure 1. Three-pipeline diagnostic framework for comparing sequential, structural, and multi-view representations*

The first pipeline (sequential only) tokenizes each code pair as code_before </s> code_after, encodes it with a fine-tuned Transformer (CodeReviewer [4]), and classifies the resulting embedding with a jointly-trained linear head. This pipeline captures lexical and semantic signals but has no explicit access to syntactic structure. The second pipeline (structural only) parses each code version into an abstract syntax tree and encodes it with a graph neural network (stacked GCN [8]). The before/after embeddings and their element-wise difference are classified by a jointly-trained linear head, capturing syntactic structure with limited lexical access. The third pipeline (multi-view, focal) concatenates frozen embeddings from both preceding pipelines into a 1,152-dimensional vector and classifies it with a lightweight multilayer perceptron (MLP). This pipeline operates under a deliberate disadvantage: It receives only fixed vectors with no encoder gradients, whereas the monoview pipelines benefit from end-to-end optimization with over 42M trainable parameters (out of ~109.7M total for the sequential encoder alone, since only the top 6 of 12 layers are unfrozen). Consequently, any performance improvement observed in the multi-view pipeline is attributable to richer representation content rather than to greater model capacity or optimization power.

The specific encoder models used in this study are concrete instantiations of the framework; any encoder producing fixed-size embeddings could serve as a substitute. Three constraints govern all design choices: (C1) controlled comparison, ensuring identical dataset, splits, weighting, and protocol across all pipelines; (C2) deliberate simplicity, using standard components so that performance differences reflect representation quality rather than architectural sophistication; and (C3) frozen embeddings, whereby each view is trained independently, its embeddings are stored as fixed vectors, and the views are combined by raw concatenation without joint optimization.

Within each cross-validation fold, the training set is further split 80/20 using a single fold from an inner StratifiedGroupKFold [29] ($k = 5$, commit-grouped, first fold held out as validation) for early stopping on the validation area under the receiver operating characteristic curve (AUC). The held-out test fold is never observed during training. The training procedure proceeds in four steps: First, the GNN is trained, frozen, and used to extract 384-dimensional structural embeddings, after which Pipeline 2 is evaluated; second, the sequential encoder is trained, frozen, and used to extract 768-dimensional embeddings, after which Pipeline 1 is evaluated; third, the frozen embeddings from both views are concatenated and used to train the MLP classifier, after which Pipeline 3 is evaluated; finally, all metrics are recorded on the same test fold to enable direct comparison.

### *3.2. Pipeline 1: Sequential View*

The sequential view is instantiated using CodeReviewer [4], a T5-based encoder [30] (12 layers, $d_{\text{model}} = 768$, 12 attention heads, ~109.7M total parameters) pre-trained on code diffs and review comments from multiple programming languages. For each code pair, the input is constructed as code_before </s> code_after, tokenized with a maximum length of 512 tokens. The top 6 encoder layers plus the classification head are unfrozen and trained with AdamW ($\text{lr} = 2 \times 10^{-5}$).

The sequence representation is obtained via attention-masked mean pooling over the encoder’s last hidden states, producing a 768-d embedding. A linear head (768 $\rightarrow$ 2) is jointly trained. After convergence, embeddings are extracted as fixed vectors. A known limitation of fixed-context transformers is that inputs exceeding the token window are truncated; here, 38.4% of pairs exceed 512 tokens, a characteristic limitation of the sequential family that multi-view fusion can partially compensate.

### *3.3. Pipeline 2: Structural View*

The structural view uses a multi-layer (stacked) GCN [8] operating on ASTs. Each function is parsed using Python’s ast module; edges are bidirectional parent-child links. ASTs exceeding 300 nodes are truncated via depth-first traversal. The architecture consists of an Embedding layer (node types $\rightarrow$ 32), followed by 3× GCNConv [8] ($\rightarrow$ 128) + BatchNorm + ReLU layers, with global mean pooling and a linear projection (128 $\rightarrow$ 128). The structural representation is $[e_{\text{before}}; e_{\text{after}}; e_{\text{before}} - e_{\text{after}}]$ = 384-d. A linear head (384 $\rightarrow$ 2) is jointly trained. After convergence, embeddings are stored as fixed vectors.

### *3.4. Pipeline 3: Multi-View Fusion*

Both monoview encoders are frozen (evaluation mode, gradients disabled). The 768-d sequential and 384-d structural embeddings are concatenated without normalization into a 1,152-d vector. A lightweight MLP (1,152 $\rightarrow$ 256 $\rightarrow$ 128 $\rightarrow$ 2, with BatchNorm, ReLU, Dropout) classifies this vector. This classifier operates under a strict disadvantage: It receives only frozen vectors and cannot shape the embedding space. The monoview pipelines benefit from end-to-end optimization with live gradients, any multi-view improvement is thus attributable to representation content, not optimization power.

### *3.5. Dataset Construction*

The dataset was constructed through four stages: Mining function-level code pairs from open-source repositories, measuring quality changes along five complementary dimensions, labeling and sampling, and validating the automated labels against expert judgment. Each stage was designed to favor label precision over coverage, because noisy positive labels would directly inflate the false positives of the downstream detectors and blur the comparison between representations. Working at the function level keeps each example small enough for both views to encode, while the commit-level grouping retained from mining prevents near-duplicate changes from leaking between training and test folds. The four stages are described in the following subsections.

#### *3.5.1. Stage 1: Mining*

52,812 function-level code pairs were extracted from 24 popular open-source Python repositories on GitHub using PyDriller [14]. Repositories were selected for popularity (>5,000 stars), active maintenance, and domain diversity (web frameworks, networking, security, command-line interface (CLI) tools, utility libraries), as listed in Table 1. For each commit modifying a .py file, the before and after versions of every function touched were extracted, retaining only pairs where both versions parse successfully and the function body changed. In addition to the repository names, Table 1 reports the primary domain of each project and its approximate GitHub star count at the time of mining.

*Table 1. Open-source Python repositories used for dataset construction*

| Repository | Domain | Stars |
| --- | --- | ---: |
| django/django | Web framework | 79k |
| pallets/flask | Web micro-framework | 68k |
| tiangolo/fastapi | Async web framework | 77k |
| psf/requests | HTTP library | 52k |
| scrapy/scrapy | Web scraping | 53k |
| psf/black | Code formatter | 39k |
| mitmproxy/mitmproxy | Proxy tool | 37k |
| python-poetry/poetry | Package management | 31k |
| celery/celery | Task queue | 25k |
| tornadoweb/tornado | Async networking | 22k |
| pydantic/pydantic | Data validation | 21k |
| aio-libs/aiohttp | Async HTTP server | 15k |
| encode/httpx | Async HTTP client | 13k |
| pytest-dev/pytest | Testing framework | 12k |
| pallets/jinja | Template engine | 10k |
| encode/starlette | ASGI framework | 10k |
| sqlalchemy/sqlalchemy | SQL toolkit | 9.6k |
| paramiko/paramiko | SSH library | 9.1k |
| pallets/click | CLI toolkit | 8.6k |
| encode/uvicorn | ASGI server | 8.5k |
| marshmallow-code/marshmallow | Serialisation | 7k |
| pallets/werkzeug | WSGI utilities | 6.8k |
| pyca/cryptography | Cryptographic library | 6.7k |
| python-attrs/attrs | Class utilities | 5.3k |
| **Total** | **24 repositories** | |

#### *3.5.2. Stage 2: Quality Measurement*

Five binary quality dimensions were computed for each pair using Radon [15], [16] and custom analysis scripts:

D1 — Cyclomatic complexity decrease [15] (fire rate: 24.8%),

D2 — Lines-of-code decrease (19.5%),

D3 — Nesting depth decrease (3.0%),

D4 — Maintainability index increase [16] (7.9%),

D5 — Refactor intent: commit message matches a 24-keyword regex (5.6%).

Each dimension captures a distinct aspect of code quality improvement. Fire rates indicate the proportion of pairs showing improvement on that dimension.

#### *3.5.3. Stage 3: Labeling and Sampling*

A pair is labeled positive ($y = 1$) if at least three dimensions improve and zero regress. This strict conjunction favors precision in labeling. From the 52,812 scored pairs, stratified random sampling yields 6,000 pairs (1,268 positive / 21.1%, 4,732 negative / 78.9%).

#### *3.5.4. Stage 4: Expert Validation*

Three independent annotators, experienced software developers, manually inspected a class-balanced random sample of 600 pairs (300 positive, 300 negative), each triple-annotated. Results: ~90% agreement with automated labels, average pairwise Cohen's $\kappa \approx 0.83$ (strong agreement), with disagreements concentrated on borderline quality-improvement cases.

Taken together, the four stages form the construction pipeline summarized in Figure 2, which traces the data from the 24 source repositories and 52,812 mined pairs, through the five quality dimensions (D1–D5) and the labeling rule, to the final set of 6,000 expert-validated pairs. The characteristics of the resulting dataset, including its class distribution, the size and agreement rate of the expert-validated sample, and the input limits of each representation family, are summarized in Table 2.

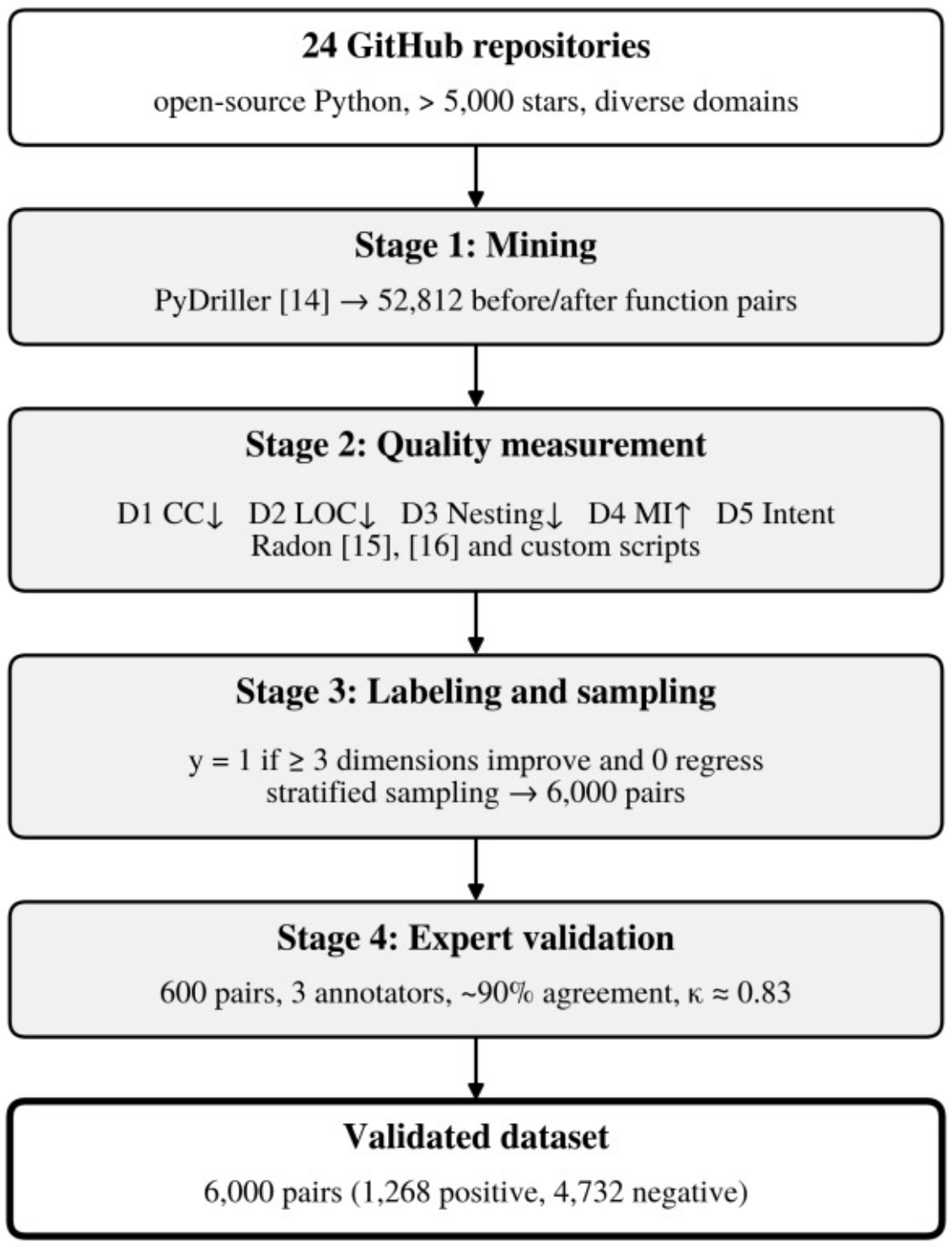

*Figure 2. Four-stage construction and validation pipeline of the refactoring dataset*

*Table 2. Summary statistics of the constructed dataset*

| Statistic | Value |
| --- | --- |
| Total mined pairs | 52,812 |
| Final sampled pairs | 6,000 |
| Positive ($y = 1$) | 1,268 (21.1%) |
| Negative ($y = 0$) | 4,732 (78.9%) |
| Source repositories | 24 |
| Expert-validated sample | 600 (10%) |
| Expert agreement | ~90% |
| Seq. truncation rate | 38.4% (>512 tokens) |
| AST node limit | 300 |

### *3.6. Class Imbalance Handling*

The dataset exhibits moderate class imbalance (21.1% positive). Weighted cross-entropy loss with $w = [1.0, N_{neg}/N_{pos}]$ gives positive samples ~3.73× weight. The same weighting applies to all pipelines.

### *3.7. Evaluation Metrics and Protocol*

All pipelines are evaluated using stratified 10-fold cross-validation with commit-level grouping (StratifiedGroupKFold [29]). Each outer fold is further split 80/20 for early stopping (Section 3.1). A typical fold contains ~4,320 train-proper, ~1,080 validation, and ~600 test samples. Five metrics are reported:

Precision measures the proportion of positive predictions that are correct. For developer-facing tools, high precision is critical because false positives erode trust: $\text{Precision} = TP/(TP + FP)$. Recall measures the proportion of actual positives detected: Recall = TP/(TP + FN). F1-score (positive class) is the primary metric, balancing precision and recall as their harmonic mean: F1 = 2 · (Precision · Recall)/(Precision + Recall). Accuracy measures overall correctness: Accuracy = (TP + TN)/N, though it can be misleading under class imbalance. AUC-ROC evaluates ranking quality across all classification thresholds, computed as the area under the receiver operating characteristic curve.

For robustness assessment, this study computes the standard deviation of each metric across the 10 folds ($\sigma_{metric}$) and the fold-level range (max − min). Lower variance indicates a representation that is less sensitive to data partitioning. Statistical comparisons use paired t-tests and Wilcoxon signed-rank tests on fold-level values, supplemented by Cohen’s $d = (M_1 - M_2)/s_{pooled}$ for effect size and win-count analysis (number of folds where one pipeline outperforms another).

## 4. Experimental Setup

All hyperparameters were fixed across folds to prevent protocol overfitting; values were selected from preliminary experiments on a held-out development split.

### *4.1. Hyperparameters*

Each pipeline component was trained with a fixed set of standard hyperparameters (Table 3). The sequential encoder, the structural GNN, and the multi-view MLP share the same inner validation split and random seed, and early stopping monitors the validation AUC on a held-out 20% split of the training data, grouped by commit to prevent leakage.

*Table 3. Hyperparameter configuration of the three pipeline components*

| Hyperparameter | Seq. Enc. | Struct. (GNN) | MV MLP |
| --- | --- | --- | --- |
| Optimizer | AdamW | Adam | Adam |
| Learning rate | $2 \times 10^{-5}$ | $1 \times 10^{-3}$ | $1 \times 10^{-3}$ |
| Max epochs | 15 | 50 | 80 |
| Early stopping | 3 (val AUC) | 12 (val AUC) | 15 (val AUC) |
| Batch size | 24 | 64 | 128 |
| Dropout | 0.1 | — | 0.3 |
| Layers unfrozen | 6 / 12 | All / 3 GCN | All / 3 FC |
| Max input | 512 tok. | 300 nodes | N/A |
| Inner val split | 80/20 | 80/20 | 80/20 |
| Outer folds | 10 | 10 | 10 |
| Seed | 42 | 42 | 42 |

The different max epoch and patience values reflect convergence characteristics, not a deliberate advantage for any pipeline. The sequential encoder fine-tunes a pre-trained model and converges quickly (mean 9.3 epochs); the GNN trains from scratch and needs longer (mean 32.0 epochs); the MLP trains on frozen vectors and converges at mean 25.0 epochs, earlier than the GNN despite higher patience. Only 1 of 30 training runs hit its epoch budget (GNN fold 9: 50/50). The early stopping statistics in Table 4 support this interpretation: Across all 10 folds, the actual number of training epochs is governed by validation performance rather than by the epoch ceiling.

*Table 4. Early stopping statistics of each pipeline component across the 10 folds*

| Component | Max Epochs | Mean Stopped | Range |
| --- | --- | --- | --- |
| CodeReviewer [4] | 15 | 9.3 | 7–14 |
| Stacked GCN [8] | 50 | 32.0 | 18–50 |
| Multi-view MLP | 80 | 25.0 | 17–41 |

### *4.2. Hardware and Runtime*

All experiments ran on a single NVIDIA A100-SXM4-80GB graphics processing unit (GPU) with PyTorch 2.6+ [31], Transformers 5.3.0, and PyTorch Geometric 2.7.0 [32]. Scikit-learn 1.5 [29] was used for cross-validation and metrics. Total 10-fold runtime: ~3,851s (~64 min). Mean fold time: ~385s.

## 5. Results and Discussion

The results are organized around the three research questions, presenting effectiveness (RQ1), statistical significance, view contributions and error analysis (RQ3), the precision-recall tradeoff, and robustness (RQ2).

### *5.1. Main Results (RQ1: Effectiveness)*

Averaged over the 10 cross-validation folds, the multi-view representation achieves the highest F1 (0.862), accuracy (0.944), AUC-ROC (0.964), and precision (0.901), as reported in Table 5. The values in the table are macro-averaged, with each fold contributing one value per metric, and the best result for each metric is shown in bold. Because early stopping relied solely on a held-out validation set, these test-fold metrics reflect genuine generalization. Recall is highest for structural (0.905 vs. 0.830 for multi-view). The pattern is clear: Enriching the representation improves the classifier’s ability to make precise positive predictions at a modest recall cost. Multi-view also exhibits the lowest standard deviation on F1, accuracy, and precision (F1 standard deviation = 0.020 vs. 0.038/0.036), indicating greater stability across data partitions. Between the two monoview baselines, the structural view substantially outperforms sequential on F1 (+8.2 percentage points, pp), accuracy, and precision. One contributing factor is differential information loss: 38.4% of pairs exceed the 512-token limit for sequential; AST truncation at 300 nodes may similarly affect a different subset of the structural view, though this rate was not measured (Section 6). For context, a majority-class baseline achieves 78.9% accuracy and 0.0 positive-class F1; multi-view exceeds this by +15.5 pp accuracy and achieves an F1 of 0.862 where the baseline produces none.

RQ1 is answered affirmatively: Enriching the code representation with complementary views significantly improves AI effectiveness. The F1 improvement is +9.0 pp over structural ($p < 0.001$, $d = 2.94$) and +17.2 pp over sequential ($p < 0.001$, $d = 5.93$). Precision gain: +22.4 pp and +31.5 pp respectively. AUC is significantly higher for both comparisons (M–Struct: $p = 0.003$, $d = 1.30$; M–Seq: $p < 0.001$, $d = 1.96$).

*Table 5. Detection performance of the three pipelines (mean ± standard deviation over 10 folds)*

| Metric | Sequential | Structural | Multi-view |
| --- | --- | --- | --- |
| F1-score | 0.690 ± 0.036 | 0.772 ± 0.038 | **0.862 ± 0.020** |
| Accuracy | 0.835 ± 0.035 | 0.886 ± 0.024 | **0.944 ± 0.010** |
| AUC-ROC | 0.945 ± 0.008 | 0.956 ± 0.012 | **0.964 ± 0.010** |
| Precision | 0.586 ± 0.075 | 0.677 ± 0.060 | **0.901 ± 0.052** |
| Recall | 0.855 ± 0.055 | **0.905 ± 0.028** | 0.830 ± 0.032 |

### *5.2. Statistical Significance*

On F1, multi-view significantly outperforms both baselines with very large effect sizes and perfect fold-level consistency (10/10 wins; Table 6). The recall decrease versus structural is systematic (0/10 wins, −7.5 pp), reflecting a genuine tradeoff; versus sequential it is not significant (paired t-test: $t = -1.12$, $p = 0.286$, $d = 0.36$; Wilcoxon: $p = 0.313$; 4/10 wins). Notably, AUC-ROC is significantly higher for multi-view versus structural ($p = 0.003$, $d = 1.30$), confirming that the multi-view representation demonstrates a genuine ranking advantage, not merely a threshold effect. The complete paired comparisons in Table 6 show large effect sizes (L) for all pipeline pairs, and none of the 95% confidence intervals includes zero, which confirms the robustness of the observed differences.

*Table 6. Paired statistical comparison of F1-scores across the 10 folds*

| Comparison | ΔF1 [95% CI] | t | p | d | Wins |
| --- | --- | --- | --- | --- | --- |
| Multi vs. Struct. | +0.090 [+0.066, +0.114] | 8.49 | <0.001*** | 2.94 (L) | 10/10 |
| Multi vs. Seq. | +0.172 [+0.147, +0.197] | 15.62 | <0.001*** | 5.93 (L) | 10/10 |
| Struct. vs. Seq. | +0.082 [+0.050, +0.114] | 5.73 | <0.001*** | 2.22 (L) | 9/10 |

### *5.3. Error Analysis (RQ3: View Contributions)*

The cumulative confusion matrices aggregated over all 10 folds ($N = 6,000$ predictions) indicate where the gains originate (Table 7); in this analysis, FPR denotes the false-positive rate among actual negatives and FNR the false-negative rate among actual positives. Multi-view reduces false positives by 85% versus sequential (121 vs. 807) and 78% versus structural (121 vs 561). When the classifier sees both views, ambiguous cases resolve: A change must look like a refactoring from both perspectives. The cost is more false negatives (216 vs. 184 for sequential and 121 for structural), some genuine refactorings well-represented by one view are missed by the consensus requirement. In practical terms, approximately 1 in 10 positive predictions is a false alarm (false discovery rate ≈ 10.3%, vs. 42.7% for sequential and 32.8% for structural). The false-positive rate relative to all negatives is just 2.6%, a substantial trust advantage for developer-facing tools.

RQ3 is answered: The structural view is the stronger individual channel (F1 = 0.772 vs. 0.690, $p < 0.001$, $d = 2.22$). The sequential view contributes lexical and semantic signals yielding +9.0 pp F1 when fused. FPR drops from 17.1% (seq) / 11.9% (struct) to 2.6% (multi), the two views act as mutual error-correction, compensating for each other’s blind spots. Precision and recall derived from the cumulative (micro-averaged) counts in Table 7 differ slightly from the mean-of-folds (macro-averaged) values in Table 5, because fold-level class distributions are not perfectly uniform.

*Table 7. Cumulative confusion matrices of the three pipelines over the 10 folds*

| Pipeline | TP | FP | TN | FN | FPR | FNR |
| --- | --- | --- | --- | --- | --- | --- |
| Sequential | 1,084 | 807 | 3,925 | 184 | 17.1% | 14.5% |
| Structural | 1,147 | 561 | 4,171 | 121 | 11.9% | 9.5% |
| **Multi-view** | **1,052** | **121** | **4,611** | **216** | **2.6%** | **17.0%** |

### *5.4. Precision-Recall Tradeoff*

The tradeoff pattern has a clear representational interpretation. Sequential achieves Precision = 0.586, Recall = 0.855, a wide net with many false alarms. Structural improves to 0.677/0.905. Multi-view reaches 0.901/0.830, trading recall for substantially higher precision. As illustrated in Figure 3, where solid and hatched bars denote precision and recall, respectively, multi-view gains +22.4 pp in precision over structural at a cost of −7.5 pp in recall. This is a natural consequence of the richer representation acting as a consensus filter: When both views must agree for a positive prediction, ambiguous cases are conservatively classified as negative, at the cost of missing some genuine refactorings visible to only one view. The net effect is beneficial for F1 because the precision gain outweighs the recall loss. This tradeoff is adjustable via the classification threshold; a systematic threshold sweep is left for future work.

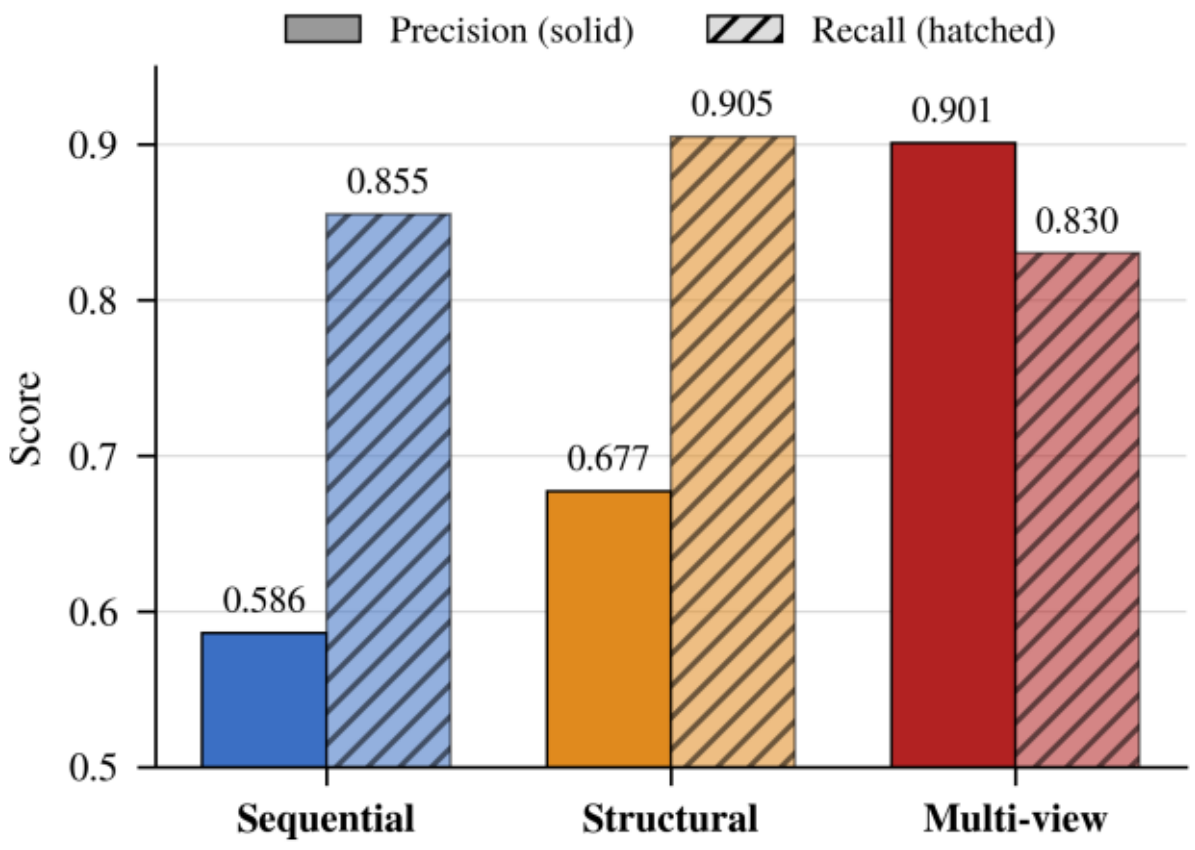

*Figure 3. Precision and recall of the sequential, structural, and multi-view pipelines*

### *5.5. Per-Fold Consistency (RQ2: Robustness)*

The fold-level results in Figure 4 show that multi-view (red bars) achieves the highest F1 on all 10 folds without exception; the dashed horizontal lines indicate the mean F1-score ($\mu$) of each pipeline. The fold-level F1 range is 0.820–0.891 (span 0.071), compared to 0.718–0.830 (0.112) for structural and 0.627–0.740 (0.113) for sequential. Multi-view’s F1 standard deviation (0.020) is 47% lower than structural (0.038) and 43% lower than sequential (0.036), confirming that combining complementary information channels yields representations that are more robust to data partitioning. RQ2 is answered affirmatively: The enriched representation yields the most consistent detection, with the lowest variance on F1, accuracy, and precision.

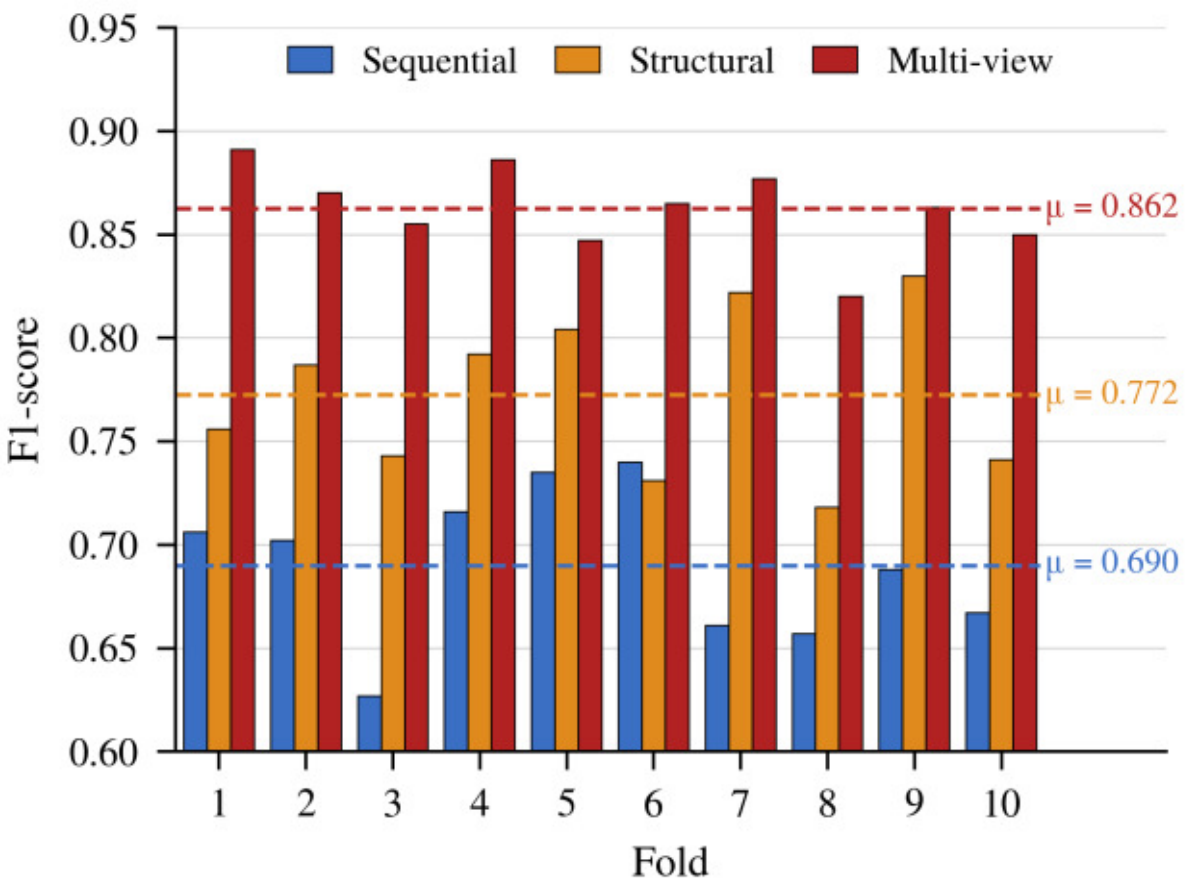

*Figure 4. Per-fold F1-scores of the three pipelines in 10-fold cross-validation*

## 6. Threats to Validity

Internal validity: Early stopping monitors validation AUC (not test AUC), ensuring clean generalization estimates. Hyperparameters were fixed across folds. The different max epoch and patience settings reflect convergence characteristics: The multi-view MLP converges earlier (mean 25.0 epochs) than the GNN (32.0) despite higher patience, confirming no training-time advantage. The multi-view pipeline operates on frozen embeddings with no encoder gradients, while monoview pipelines benefit from end-to-end optimization with full gradient access (over 42M trainable parameters for the sequential encoder, and ~58K for the GNN), making it unlikely that the multi-view classifier’s capacity explains its advantage. One asymmetry remains: The multi-view pipeline uses a three-layer MLP, whereas the monoview pipelines use a single linear head. The MLP can learn non-linear feature interactions that a linear classifier cannot, even from frozen inputs. A linear head on the concatenated frozen embeddings would provide a stricter control; this ablation is left for future work. The frozen design may underestimate multi-view benefit since views cannot adapt to each other.

External validity: Limited to Python from 24 repositories. Python’s clean AST structure may favor the structural view. The 6,000-pair sample may not fully represent the 52,812-pair pool. The sequential truncation rate (38.4% of pairs exceed 512 tokens) is reported, but the corresponding AST truncation rate at 300 nodes was not measured, preventing a symmetric assessment of information loss across views. Extension to multiple languages and larger datasets is necessary.

Construct validity: The five quality dimensions [15], [16] are proxies, not expert judgments. The 3-of-5 threshold influences class distribution. Crucially, no dimension verifies behavior preservation: A commit that changes external behavior could still improve all five metrics, meaning some positive labels may not correspond to true refactorings. Expert validation on 600 pairs yielded ~90% agreement; ~10% disagreement represents label noise. The definition of “refactoring” as quality improvement differs from catalog-based definitions [9].

## 7. Conclusion

This paper investigated a representation-first approach to improving AI effectiveness on code tasks. Using refactoring detection as a case study, a sequential view (CodeReviewer) was integrated with a structural view (a stacked GCN) through a frozen concatenation design that isolates representation content as the key variable. The multi-view representation achieved an F1-score of $0.862 \pm 0.020$, significantly outperforming both baselines with perfect fold-level consistency. Precision reached 90.1%, reducing false positives by 85% versus the sequential baseline at a modest recall cost. Multi-view also yields the lowest variance on F1, accuracy, and precision. The multi-view classifier operates on frozen embeddings without any encoder gradient access, demonstrating that the gain comes from richer representation content, not optimization power.

The broader implication is that representation quality deserves as much attention as model architecture in AI-assisted software engineering. Enriching the representation is a model-agnostic strategy complementary to advances in model design. Future work should pursue: (1) Validating on additional code tasks (clone detection, bug detection); (2) Comparing against classifiers trained on raw quality metrics to disentangle representation learning from label structure; (3) Exploring joint training and attention-based fusion; (4) Extending to multiple languages; (5) Investigating label noise sensitivity by varying the labeling threshold; and (6) Testing a linear classifier on the concatenated frozen embeddings to isolate the contribution of the MLP’s non-linear capacity from the multi-view representation itself.